%% file: main.tex
\documentclass[sigplan,nonacm]{acmart}
\usepackage{amsmath} 
\usepackage{amssymb}

\usepackage{xspace}
\usepackage{multirow}
\usepackage{enumitem}
\usepackage{cleveref}

\usepackage{algorithm}
\usepackage[noend]{algpseudocode}

\usepackage{tikz} \usetikzlibrary{arrows.meta,positioning,fit,calc}

\usepackage[normalem]{ulem}

\newcommand{\acnym}{CARE-PIC\xspace}
\newcommand{\NoRepair}{No-repair\xspace}
\newcommand{\acnymht}{\acnym-HT\xspace}

\newcommand{\circled}[1]{%
  \tikz[baseline=(char.base)]{
    \node[circle,fill=black,text=white,
          inner sep=1.2pt,font=\scriptsize\bfseries] (char) {#1};
  }%
}

\newcommand{\initials}[1]{}
\newcommand{\AN}[1]{}
\newcommand{\ES}[1]{}
\newcommand{\note}[1]{}
\newcommand{\xutong}[1]{}
\newcommand{\todo}[1]{}

\newcommand{\datanum}[1]{#1}

\input{figs/numbers}

\usepackage{microtype}
\begin{document}

\title{CARE-PIC: Context-Adaptive Reuse Engine for Position-Independent KV Caching}

\author{Ebod Shojaei}
\affiliation{%
  \institution{University of Washington}
  \city{Tacoma}
  \state{WA}
  \country{USA}}
\email{eshojaei@uw.edu}

\author{Adil Nadeem}
\affiliation{%
  \institution{University of Washington}
  \city{Tacoma}
  \state{WA}
  \country{USA}}
\email{adiln@uw.edu}

\author{Zhi-Qi Cheng}
\affiliation{%
  \institution{University of Washington}
  \city{Tacoma}
  \state{WA}
  \country{USA}}
\email{zhiqics@uw.edu}

\author{John C.S. Lui}
\affiliation{%
  \institution{The Chinese University of Hong Kong}
  \city{Hong Kong}
  \country{Hong Kong}}
\email{cslui@cse.cuhk.edu.hk}

\author{Xutong Liu}
\affiliation{%
  \institution{University of Washington}
  \city{Tacoma}
  \state{WA}
  \country{USA}}
\email{xutongl@uw.edu}


\input{0-abstract}

\maketitle

\input{1-introduction}

\input{2-background}

\input{3-methodology}

\input{4-evaluation}

\input{5-related}

\input{6-conclusion}

\begin{acks}
Generative AI tools were used during the preparation of this manuscript for editing author-created figures and drafting assistance.
\end{acks}

\bibliographystyle{ACM-Reference-Format}
\bibliography{references}

\end{document}

%% file: figs/numbers.tex
\newcommand{\CPBytesPerTokLlama}{131072}

\newcommand{\CPChunksHotpotQA}{8.6}

\newcommand{\CPChunksMultiNews}{2.9}

\newcommand{\CPChunksPassageRet}{30.0}
\newcommand{\CPChunksSAMSum}{53.5}

\newcommand{\CPCtxShareMax}{99.7}
\newcommand{\CPCtxShareMin}{97.5}

\newcommand{\CPDAblContentRepairPts}{-0.75}

\newcommand{\CPDAblNoRepairPts}{-1.66}

\newcommand{\CPDAblQkPts}{-4.96}

\newcommand{\CPDAblRerankPts}{-1.63}

\newcommand{\CPDDensePruneVsEpicPts}{-2.13}

\newcommand{\CPDNoRepairVsEpicPts}{-3.62}

\newcommand{\CPDOursVsDensePrunePts}{+3.09}
\newcommand{\CPDOursVsDensePrunePtsHi}{+4.46}
\newcommand{\CPDOursVsDensePrunePtsLo}{+1.35}

\newcommand{\CPDOursVsEpicPts}{+0.96}
\newcommand{\CPDOursVsEpicPtsHi}{+3.36}
\newcommand{\CPDOursVsEpicPtsLo}{-1.70}

\newcommand{\CPDOursVsRandHeldOutQaPts}{+20.67}
\newcommand{\CPDOursVsRandHeldOutQaPtsHi}{+25.12}
\newcommand{\CPDOursVsRandHeldOutQaPtsLo}{+15.27}

\newcommand{\CPDOursVsRandN}{2394}
\newcommand{\CPDOursVsRandPts}{+9.18}
\newcommand{\CPDOursVsRandPtsHi}{+13.67}
\newcommand{\CPDOursVsRandPtsLo}{+5.35}

\newcommand{\CPDRFiftyPts}{+0.34}

\newcommand{\CPDRFortyFivePts}{+0.56}

\newcommand{\CPDRFortyPts}{+2.25}
\newcommand{\CPDRFortyPtsHi}{+4.40}
\newcommand{\CPDRFortyPtsLo}{+0.12}

\newcommand{\CPDRSixtyFivePts}{-0.28}

\newcommand{\CPDRThirtyFivePts}{+0.67}

\newcommand{\CPDRTwentyFivePts}{-1.29}

\newcommand{\CPDRandVsEpicK}{12}

\newcommand{\CPDRandVsEpicPts}{-8.22}
\newcommand{\CPDRandVsEpicPtsHi}{-2.75}
\newcommand{\CPDRandVsEpicPtsLo}{-14.19}

\newcommand{\CPDWfiftyVsEpicPts}{-3.67}

\newcommand{\CPDWfiftyVsOursPts}{-4.63}

\newcommand{\CPDsHotpotQAPts}{+1.88}

\newcommand{\CPDsMuSiQuePts}{+1.95}

\newcommand{\CPDsMultiNewsPts}{-0.96}

\newcommand{\CPDsNeedlePts}{-2.90}
\newcommand{\CPDsNeedlePtsHi}{+4.13}
\newcommand{\CPDsNeedlePtsLo}{-8.70}

\newcommand{\CPDsPassageRetPts}{+11.79}

\newcommand{\CPDsSAMSumPts}{+4.21}

\newcommand{\CPDsTwoWikiPts}{+2.93}

\newcommand{\CPIrrelChunksHotpotQA}{74}
\newcommand{\CPIrrelChunksMuSiQue}{87}

\newcommand{\CPIrrelChunksPassageRet}{94}

\newcommand{\CPIrrelTokensHotpotQA}{62}

\newcommand{\CPIrrelTokensPassageRet}{94}

\newcommand{\CPKvMbRowEpic}{1290}
\newcommand{\CPKvMbRowFr}{1290}

\newcommand{\CPKvMbRowOurs}{523}

\newcommand{\CPKvMbRowWfifty}{267}

\newcommand{\CPKvShareCacheBlendOfFr}{100.0}

\newcommand{\CPKvShareEpicOfFr}{100.0}
\newcommand{\CPKvShareFrOfFr}{100.0}
\newcommand{\CPKvShareNoRepairOfFr}{100.0}
\newcommand{\CPKvShareOursOfFr}{40.5}
\newcommand{\CPKvShareRandOfFr}{40.5}
\newcommand{\CPKvShareWfiftyOfFr}{20.7}

\newcommand{\CPLooOursVsRandOf}{12}

\newcommand{\CPMdePerCellPts}{5.26}

\newcommand{\CPMdePooledPts}{3.61}

\newcommand{\CPNumCells}{21}
\newcommand{\CPNumDatasets}{7}

\newcommand{\CPNumDsOursFasterFr}{7}

\newcommand{\CPNumPrimaryCells}{12}

\newcommand{\CPPromptLenRatio}{5.9}

\newcommand{\CPRelevantTokensMax}{38}
\newcommand{\CPRelevantTokensMin}{23}
\newcommand{\CPRepairShareHotpotQA}{7}

\newcommand{\CPRepairShareSAMSum}{65}

\newcommand{\CPRetentionCacheBlendOfFr}{90.7}
\newcommand{\CPRetentionDensePruneOfFr}{86.2}
\newcommand{\CPRetentionEpicOfFr}{92.0}
\newcommand{\CPRetentionFrOfFr}{100.0}
\newcommand{\CPRetentionNoRepairOfFr}{82.2}

\newcommand{\CPRetentionOursOfFr}{94.6}
\newcommand{\CPRetentionRFiftyOfFr}{89.7}
\newcommand{\CPRetentionRFortyFiveOfFr}{90.5}
\newcommand{\CPRetentionRFortyOfFr}{97.0}
\newcommand{\CPRetentionRSixtyFiveOfFr}{87.3}
\newcommand{\CPRetentionRThirtyFiveOfFr}{91.0}
\newcommand{\CPRetentionRTwentyFiveOfFr}{83.4}
\newcommand{\CPRetentionRandOfFr}{69.8}
\newcommand{\CPRetentionWfiftyOfFr}{82.1}

\newcommand{\CPSelectMax}{0.183}

\newcommand{\CPSelectMin}{0.009}
\newcommand{\CPSelectSeconds}{0.090}
\newcommand{\CPSelectShareOfTtft}{43.0}

\newcommand{\CPSpeedupAblQk}{13.0}

\newcommand{\CPSpeedupCacheBlendOverFr}{2.76}

\newcommand{\CPSpeedupEpicOverFr}{3.22}

\newcommand{\CPSpeedupEpicSAMSum}{0.82}

\newcommand{\CPSpeedupFrOverFr}{1.00}

\newcommand{\CPSpeedupNoRepairOverFr}{8.80}

\newcommand{\CPSpeedupOursLinkOnly}{7.38}

\newcommand{\CPSpeedupOursOverFr}{4.25}

\newcommand{\CPSpeedupOverFr}{4.25}
\newcommand{\CPSpeedupRFiftyOverFr}{4.40}
\newcommand{\CPSpeedupRFortyFiveOverFr}{4.74}
\newcommand{\CPSpeedupRFortyOverFr}{4.89}
\newcommand{\CPSpeedupRSixtyFiveOverFr}{3.91}
\newcommand{\CPSpeedupRThirtyFiveOverFr}{5.02}
\newcommand{\CPSpeedupRTwentyFive}{5.6}
\newcommand{\CPSpeedupRTwentyFiveOverFr}{5.56}
\newcommand{\CPSpeedupRandOverFr}{5.22}

\newcommand{\CPSpeedupWfiftyOverFr}{4.62}

\newcommand{\CPTtftCutVsEpic}{25}

\newcommand{\CPTtftEpic}{0.278}

\newcommand{\CPTtftLinkEpic}{0.278}

\newcommand{\CPTtftLinkOurs}{0.119}
\newcommand{\CPTtftNoRepair}{0.102}
\newcommand{\CPTtftOurs}{0.209}

%% file: 0-abstract.tex
\begin{abstract}
Position-independent caching (PIC) accelerates large language model serving by compiling reusable context chunks once and assembling their key-value (KV) caches on demand. This is especially useful for retrieval-augmented generation, where many requests reuse overlapping documents in different orders. However, PIC introduces \emph{context staleness}: independently compiled chunks encode local positions, so naively linked caches suffer from positional misalignment and repeated position-zero attention sinks.
Prior link-time repair engines differ only in which tokens they recompute, yet all of them assemble every cached chunk, regardless of its relevance to the query. A request therefore retains substantial context the model does not need: in our workloads, \CPIrrelChunksHotpotQA--\CPIrrelChunksPassageRet\% of chunks are irrelevant to the query. Repair cannot remove this \emph{dilution}, the spreading of attention over keys the query does not need, and full assembly pins the resident KV cache at the full context size regardless of how little of it the query needs.

Based on this observation, we propose \acnym (\textbf{C}on\-text-\textbf{A}dap\-tive \textbf{R}euse \textbf{E}n\-gine for \textbf{P}o\-si\-tion-\textbf{I}n\-de\-pen\-dent \textbf{C}ach\-ing), a link-time engine that decides \emph{which cached chunks to reuse} before repairing them, working at two levels. At the coarse chunk level, \acnym ranks cached chunks against the query with a lightweight encoder and retains the highest-ranked whole chunks within a token budget in their original order. At the fine-grained token level, it repairs only the survivors, recomputing the leading tokens of each one under correct global positions. Resident KV and downstream attention therefore scale with the retained chunks rather than the full context.
\acnym preserves \CPRetentionOursOfFr\% of full-recompute QA-F1 at a \CPSpeedupOverFr$\times$ time-to-first-token (TTFT) speedup and \CPKvShareOursOfFr\% of full-context KV in the four question-answering workloads across three models. Relative to EPIC-128, the strongest repair-only baseline, it cuts TTFT by \CPTtftCutVsEpic\% with less than half the resident KV at matched quality, and a matched random control attributes \CPDOursVsRandPts{} QA-F1 points
to relevance ranking rather than to shortening the context.
\end{abstract}

%% file: 1-introduction.tex
\section{Introduction}
\label{sec:intro}

Large language models (LLMs) are increasingly deployed in long-context workloads such as retrieval-augmented generation (RAG)~\cite{lewis2020rag}, tool use~\cite{schick2023toolformer}, and agentic workflows~\cite{yao2022react}. In these settings, serving latency is often dominated by \emph{prefill}~\cite{zhong2024distserve,patel2024splitwise}: before generating the first output token, the model must process the entire prompt and materialize key-value (KV) vectors at every transformer layer. As prompts grow from short instructions to multi-document contexts, reducing redundant prefill computation becomes central to low-latency LLM serving~\cite{yao2025cacheblend,gim2024promptcache}.

Context caching reduces this cost by precomputing KV vectors for recurring text segments such as system prompts, few-shot examples, and retrieved documents. Prefix caching~\cite{kwon2023vllm,zheng2024sglang} provides exact reuse when the cached segment appears at the beginning of the prompt, but a RAG request may combine many retrieved chunks in different orders, and at most one of them can be reused as a prefix. The rest must be recomputed even if they have appeared in many previous requests.

Position-independent caching (PIC)~\cite{hu2025epic,yao2025cacheblend} generalizes prefix caching by compiling each chunk independently and assembling the cached KV states at serving time, so that any subset or permutation of cached chunks can be linked into a prompt. The benefit comes at the cost of \emph{context staleness}: each chunk is compiled as if it began at position zero, so its cached states do not reflect the global position or cross-chunk context they would have seen during full recomputation, and when chunks are concatenated, repeated local position-zero tokens act as spurious attention sinks while attention scores across chunks become positionally misaligned.

A PIC serving system therefore needs \emph{link-time repair}: partial recomputation that corrects stale KV states after independently compiled chunks are concatenated. Prior repair engines occupy two ends of a design space. CacheBlend~\cite{yao2025cacheblend} selects tokens by measuring KV-state deviation with an additional forward pass, which adapts to the data but requires full attention over the prompt and dominates time-to-first-token (TTFT) on long inputs. EPIC~\cite{hu2025epic} applies a structural rule, recomputing the first $k$ tokens of each non-initial chunk, which is efficient but spends the same budget on every chunk.  Both engines share an assumption that has gone unexamined: every cached chunk that the request names is assembled, and the link step only decides which of its tokens to recompute.

\begin{figure}[t]
\centering
\includegraphics[width=\columnwidth]{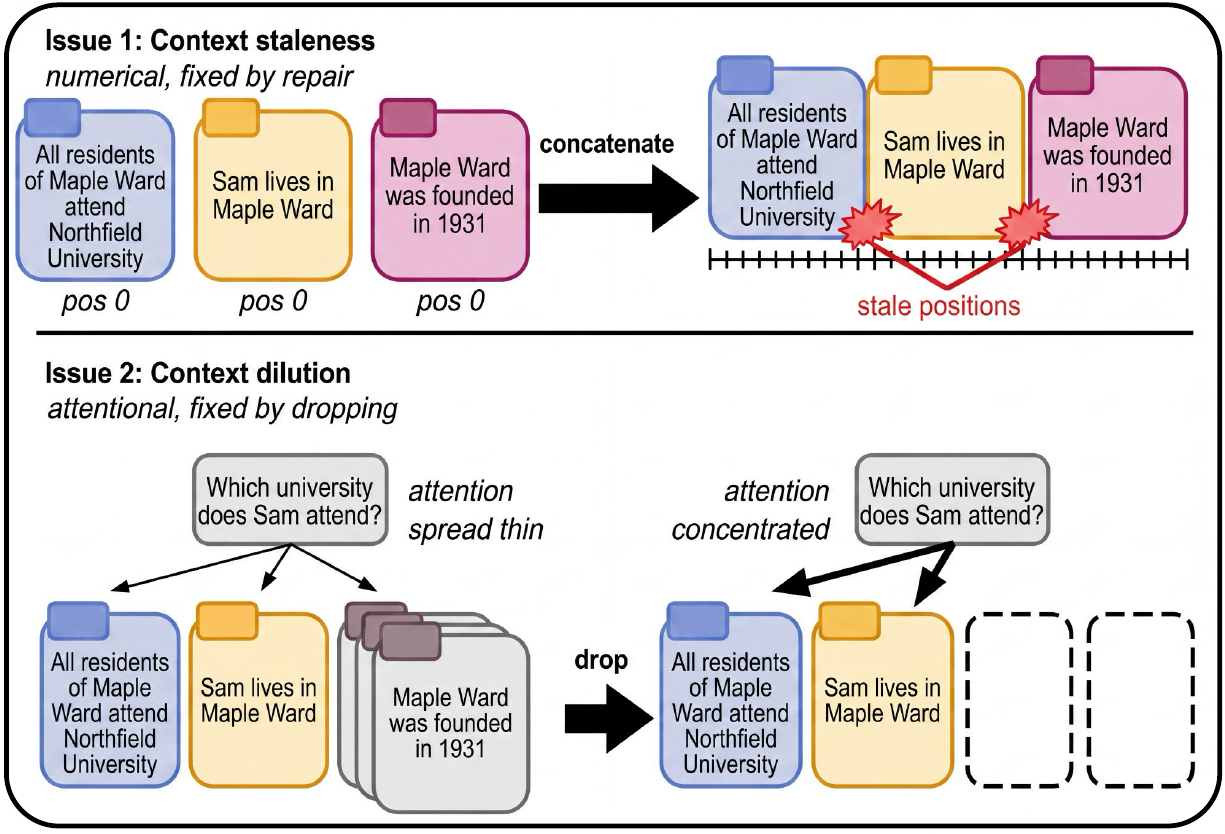}
\caption{The two issues of the PIC link step. Staleness is numerical and is fixed by repair; dilution is attentional and is fixed by dropping. Neither fix substitutes for the other.
}
\label{fig:twoissues}
\end{figure}

This assumption leaves half of the problem unaddressed. PIC repair assumes that every chunk should be kept, yet much of the context assembled for a RAG prompt is irrelevant to the current query. Consider the request in \Cref{fig:twoissues}, which asks which university Sam attends and names three kinds of cached chunk: one says that residents of Maple Ward attend Northfield University, one says that Sam lives in Maple Ward, and the rest describe the ward itself, such as its founding in 1931, and carry no part of the answer. Every prior engine assembles, repairs, and holds all of them. The same pattern appears at larger scale in agentic coding workloads: an agent asked why a unit test fails may hold every file of the repository as a compiled chunk, and only the failing test and the module it imports carry the answer. Across our workloads, \CPIrrelChunksHotpotQA--\CPIrrelChunksPassageRet\% of assembled chunks are irrelevant to the answer. Keeping them is not free even when their cached values are exact. We call this second issue \emph{dilution}, in the chemist's sense: adding solvent leaves the solute unchanged but lowers its concentration. The answer-bearing chunks are untouched by the distractors around them, but softmax divides a fixed unit of attention among every key in the prompt, so the share reaching the evidence shrinks with each irrelevant chunk~\cite{liu2024lost}, while the resident cache and every attention pass grow with the whole solution. The two issues differ in kind:

\begin{itemize}[leftmargin=*,topsep=2pt,itemsep=1pt]
\item \textbf{Staleness} is a numerical error: the stored values are wrong. It is fixed by \emph{repair}.
\item \textbf{Dilution} is an attention error: the values may be exactly right, but they describe text the query does not need. It is fixed by \emph{dropping}.
\end{itemize}
Neither fix substitutes for the other. Repairing an irrelevant chunk makes it accurate, not relevant. Dropping distractors while the survivors are stale leaves the model attending to fewer positions, all of them corrupted. Dropping also provides a capability that repair-only systems do not have: because the surviving chunks' KV is already materialized, discarding the rest requires only compaction rather than recomputation, and the dropped rows leave the resident cache and every downstream attention pass.

\begin{figure}[t]
\centering
\includegraphics[width=\columnwidth]{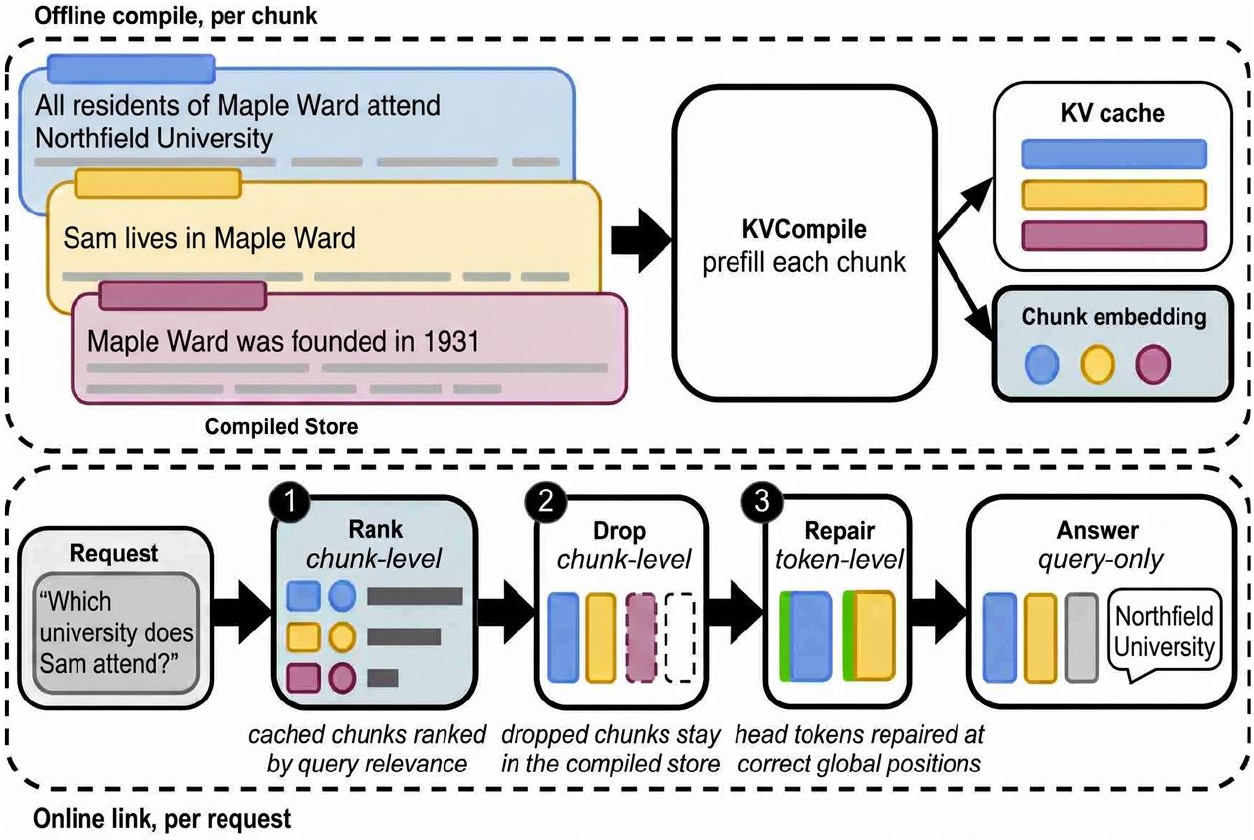}
\caption{\acnym compile--link pipeline. Offline compile (top) runs once per chunk and persists across requests; online link (bottom) runs per request.
}
\label{fig:pipeline}
\end{figure}

To address both issues, we propose \acnym (\textbf{C}on\-text-\textbf{A}dap\-tive \textbf{R}euse \textbf{E}n\-gine for \textbf{P}o\-si\-tion-\textbf{I}n\-de\-pen\-dent \textbf{C}ach\-ing). Operationally, each request is processed as follows (\Cref{fig:pipeline}):
\circled{1} \textbf{rank} cached chunks against the query with a lightweight dense bi-encoder;
\circled{2} \textbf{drop} lower-ranked whole chunks until the context budget is met; and
\circled{3} \textbf{repair} the leading tokens of each surviving chunk under correct global positions.

Our link engine works at two levels. Its \emph{coarse chunk-level} stage decides admission: a ranking inspired by dense retrieval scores every cached chunk against the query with a lightweight bi-encoder, and \acnym drops all but the highest-ranked share of document tokens, whole chunks only, assembling the survivors in their original order so that compaction introduces no new positional error. In the example above, the rest of the repository is dropped and the failing test and its module are linked. Its \emph{fine-grained token-level} stage repairs the survivors with a leading-window rule inspired by EPIC's boundary recomputation~\cite{hu2025epic}: it recomputes the first $k$ tokens  \emph{within} each surviving chunk under correct global positions. The compile step is offline and request-agnostic, storing each chunk's KV and one chunk embedding, so the document side of the ranking is never paid online. Both link stages run online, per request, but only the chunk-level stage reads the request, at the cost of one query embedding and one dot product per chunk. The linker runs on the sparse recomputation path that PIC already provides and shrinks the resident per-request cache to the selected context.

Two findings shape this design: the ranking signal must come from outside the served model, whose own $q{\cdot}k$ attention scores change QA-F1 by \CPDAblQkPts{} points at a matched budget, and once dilution is removed, a structural repair rule such as EPIC's leading window~\cite{hu2025epic} suffices, since choosing the repair set by content, as adaptive engines do~\cite{yao2025cacheblend}, changes QA-F1 by only \CPDAblContentRepairPts{} points.

To summarize, we make the following contributions:
\begin{enumerate}[leftmargin=*,topsep=2pt,itemsep=1pt]
\item \textbf{Problem formulation.} We separate two issues in the PIC link step, numerical staleness and attentional dilution, and show that prior repair engines correct only the first while holding resident KV at the full context size, with relevance-aware dropping improving QA-F1 by \CPDOursVsRandPts{} points over matched random shortening.

\item \textbf{System design.} We present \acnym, a two-level link engine that drops whole chunks by query relevance before applying token-level leading-window repair to the survivors, able to store one embedding per chunk at compile time so that online selection costs $O(Cd)$ for $C$ selected chunks and an embedding width of $d$.

\item \textbf{Evaluation.} We evaluate \acnym on a vLLM/KVLink implementation across \CPNumPrimaryCells{} primary dataset--model cells, where it preserves \CPRetentionOursOfFr\% of full-recompute QA-F1 at a \CPSpeedupOverFr$\times$ TTFT speedup and \CPKvShareOursOfFr\% of full-context KV, reducing TTFT by \CPTtftCutVsEpic\% relative to EPIC-128 at matched quality.

\end{enumerate}

%% file: 2-background.tex
\section{Background and Motivation}
\label{sec:background}

This section states the serving and caching concepts behind \acnym, examines the two issues of the PIC link step, and ends with the two observations that make chunk dropping practical.

\subsection{From Prefix Caching to Position-Independent Caching (PIC)}

LLM inference proceeds in two phases~\cite{zhong2024distserve}: \emph{prefill} processes the whole prompt in parallel and stores each token's keys and values as the KV cache, and \emph{decode} generates one token at a time over that cache. Time-to-first-token (TTFT) measures the prefill path~\cite{yu2022orca}. Retrieved context dominates RAG prompts~\cite{jin2024ragcache,yao2025cacheblend,hu2025epic}. In the workloads of \Cref{sec:setup}, immutable context tokens average \CPCtxShareMin--\CPCtxShareMax\% of each prompt, so recomputing them for every request wastes GPU cycles even when the same documents recur. Prefix caching~\cite{kwon2023vllm,zheng2024sglang} reuses KV vectors for text that appears verbatim at the start of a prompt; in a RAG request containing many retrieved documents in varying order, only the first can be reused, and the rest must be recomputed regardless of how often they have appeared. PIC~\cite{hu2025epic,yao2025cacheblend} removes this constraint by separating cache reuse into a compile step and a link step. In the compile step, each chunk is prefilled independently with local position IDs beginning at zero, and its KV vectors are stored without knowledge of neighboring chunks. In the link step, the serving system retrieves the compiled chunks, concatenates their cached states in the requested order, recomputes a small subset of tokens to repair the staleness described next, and then runs the query and the decode path. PIC thus allows arbitrary subsets and permutations of compiled chunks to be reused~\cite{hu2025epic}.

\subsection{Issue 1: Context Staleness in PIC}
\label{sec:staleness}

Chunk independence creates \emph{context staleness}. A chunk compiled at local position zero has not seen the chunks that precede it in the linked prompt, and its rotary positional embedding (RoPE) reflects local rather than global offsets~\cite{su2024roformer}. When multiple chunks are concatenated, two effects follow. First, cross-chunk attention scores are positionally misaligned because relative distances are computed from stale local positions. Second, the first tokens of every compiled chunk were compiled at position zero, the position at which models learn to place the sequence-start token that absorbs disproportionate attention mass~\cite{xiao2024streamingllm}. EPIC's analysis of naive PIC assembly~\cite{hu2025epic} shows that these tokens keep behaving as sinks after concatenation, so a linked prompt carries $C$ spurious attention sinks at chunk boundaries that divert attention from semantically relevant positions. Link-time repair recomputes a subset of tokens under correct global positions and writes their fresh KV back into the assembled cache. Recomputing every token recovers full quality but gives up the benefit of caching, so every PIC system must \emph{select a small repair set} that captures the stale states most likely to affect generation quality.

\subsection{Prior Link-Time Repair Engines}
\label{subsec:link-algos}

\smallskip\noindent\textbf{CacheBlend.} CacheBlend~\cite{yao2025cacheblend} is data-adaptive. It runs a full first-layer forward over all tokens with correct global positions, computes the Euclidean distance between new and cached key/value vectors at each position, and recomputes the fraction $r$ of tokens with the highest deviation at all subsequent layers. Its first-layer forward is $O(L^2)$ self-attention over the whole context of $L$ prompt tokens, comparable to full prefill on long inputs and the primary latency bottleneck in practice~\cite{hu2025epic}.

\smallskip\noindent\textbf{EPIC (LegoLink).} EPIC~\cite{hu2025epic} applies a static repair rule: recompute the first $k$ tokens of each non-initial chunk under correct global positions, a leading window \emph{within} the chunk. This directly targets the artificial sinks of \Cref{sec:staleness}: recomputing boundary tokens with correct positions removes their false position-zero identity. Token selection is $O(1)$ and the link-forward cost is $O(L)$, linear in the prompt length, where every chunk gets the same budget whether or not the query needs it.

\smallskip\noindent\textbf{The shared assumption.} Both engines take the assembled chunk set as given. They differ in how they choose tokens inside it, but every cached chunk that the request names is concatenated, attended over at every layer, and held in the resident per-request cache. Repair therefore trades latency for quality without reducing resident KV: every repair-only engine holds \CPKvMbRowFr\,MB of document KV per request in our workloads, the same as full recompute (\Cref{sec:eval-main}). Nor could the query change what repair produces: with the query after the documents, causal attention makes every document token's KV independent of it. The query can only decide which document tokens the model attends to, not which ones enter the assembled context.

\subsection{Issue 2: Context Dilution in PIC}
\label{sec:dilution}

\smallskip\noindent\textbf{Most assembled context is irrelevant to the query.} We label a chunk \emph{answer-containing} if it includes a gold answer string. Across the five retrieval-oriented workloads of \Cref{sec:setup}, prompts contain \CPChunksHotpotQA--\CPChunksPassageRet{} chunks on average, and \CPIrrelChunksHotpotQA--\CPIrrelChunksPassageRet\% of chunks and \CPIrrelTokensHotpotQA--\CPIrrelTokensPassageRet\% of tokens contain no answer string, an approximate bound on irrelevance. Even with a perfectly repaired cache, the model must spread attention across all of it.

\smallskip\noindent\textbf{Why repair cannot remove dilution.} Attention at every layer is a softmax over all keys in the assembled prompt, so the mass reaching the answer-bearing keys is bounded by their share of the exponentiated scores. Each irrelevant key that scores near them takes mass away, and no repair budget changes this, because repair only makes irrelevant keys more accurate. Lost-in-the-middle~\cite{liu2024lost} concerns where evidence sits within a fixed prompt and is addressed by reordering. Dilution concerns what the prompt contains and is addressed only by omission, which is why \acnym never reorders anything and why the random control of \Cref{sec:eval-control} isolates removal alone.
 
\subsection{Two Observations Behind \acnym}
\label{sec:observations}
 
\smallskip\noindent\textbf{The cost effect of dropping.} Repair and dropping sit on opposite sides of the cost ledger. Every repaired token is a forward pass through all layers that attends over the whole assembled cache, so repair adds work in proportion to the tokens it touches and the context they attend over. Dropping a chunk adds no work: its KV already sits in the compiled store, so leaving it out means not loading it, not attending over it at any layer, and not holding it in GPU memory. The saving compounds through the request. With a keep share of $\rho$, the surviving boundary windows are fewer by $\rho$ and each attends over a cache shorter by $\rho$, so repair work falls roughly as $\rho^2$. Query prefill and every decode step attend over $\rho L$ tokens instead of $L$, and resident KV per request is $\rho L$. Dropping is the only link-time action that makes every later step cheaper, whereas repair makes them more accurate but never cheaper. This is why \acnym drops before it repairs. Dropping adds only one cost of its own: deciding which chunks to drop, which means scoring every cached chunk against the query.
 
\smallskip\noindent\textbf{Where the signal should come from.} To drop, something must score every cached chunk against the query. The cheapest source is the served model itself: the compiled cache already stores each chunk's pre-RoPE key vectors~\cite{hu2025epic}, so scoring the query against them costs no extra forward pass. But those keys were compiled at position zero with no cross-chunk context. They describe how a chunk looked in isolation, not how the model will attend to it in the assembled request, and at a matched budget this signal falls \CPDAblQkPts{} QA-F1 points below an external dense retriever (\Cref{sec:eval-abl}). The signal must therefore come from outside the model, and PIC's compile-link split makes that affordable: the document side of a bi-encoder depends only on the chunk, so it is computed once, in the offline pass that compiles the chunk's KV, and stored with it. What remains online is one query embedding and one dot product per chunk, linear in the number of chunks and independent of prompt length. A cross-encoder, which reads query and chunk jointly, cannot be precomputed this way and gains nothing at this budget (\Cref{sec:eval-abl}).

%% file: 3-methodology.tex
\section{\acnym Design}
\label{sec:design}

This section describes how \acnym removes both issues of \Cref{sec:background} in one link step (\Cref{fig:pipeline}) and how it is deployed in vLLM (\Cref{sec:impl}). \acnym links at two levels: a coarse chunk-level stage decides which cached chunks to assemble at all, and a fine-grained token-level stage, a leading-window repair inspired by EPIC's boundary recomputation~\cite{hu2025epic}, corrects the staleness of the survivors. Its design follows three principles: (a) admission is decided \emph{before} assembly, so that unselected chunks never enter the resident cache or the attention computation, (b) selection keeps whole chunks in their relative order, so that dropping introduces no new positional error, and (c) the online selector stays cheap, with document-side work in the compile step and link-time cost linear in the number of chunks.

\subsection{Overview}

\acnym operates within the EPIC compile-link framework~\cite{hu2025epic}, and the compile step can additionally store one retriever embedding per chunk. The novelty lies in the link step: instead of concatenating every chunk the request names and repairing inside the result, \acnym inserts a selection stage between retrieval and assembly and performs the following for each request (\circled{1}--\circled{3} in \Cref{fig:pipeline}):
\begin{enumerate}[leftmargin=*,topsep=2pt,itemsep=1pt]
\item \textbf{Rank} (chunk-level): score every cached chunk against the query with a lightweight bi-encoder, using embeddings that the compile step can store.
\item \textbf{Drop} (chunk-level): select whole chunks in descending rank until the document-token budget is met, then assemble the survivors in their original relative order.
\item \textbf{Repair} (token-level): recompute a leading window \emph{within} each surviving chunk, its first $k$ tokens, under correct global positions.
\end{enumerate}

Finally, the request-specific query tokens are prefilled over the repaired survivors before decoding. Compile is offline and request-agnostic: its outputs, chunk KV and chunk embedding, can persist in the compiled store across requests. Both link stages are online. Note that dropping is a link-time decision rather than a compile-time one, because it needs the query, which the compile step never sees, so only the document side of the ranking moves offline. Let $C$ be the number of cached chunks a request names and $d$ the embedding width. Admission is then recomputed at run time for each request at $O(Cd)$ cost, without removing anything from the store, so a chunk dropped for one request is linked for the next at no compile cost, and only step \circled{1} reads the request. The repair rule is query-agnostic and inspired by EPIC's boundary recomputation~\cite{hu2025epic}.

\subsection{Compile-Time Embeddings and Link-Time Ranking}
\label{sec:compile}
\label{sec:rank}

\acnym needs a relevance signal that is available at link time without a forward pass through the served model, and the compile step provides it. Alongside the standard compiled KV cache, stored exactly as in EPIC, \acnym runs the document side of a dense bi-encoder over the chunk text~\cite{reimers2019sentencebert,karpukhin2020dpr} and stores the resulting vector $\mathbf{e}_c$ with the chunk's cache entry. Chunks are embedded whole, not token by token. Like the compiled KV cache, the embedding depends only on the chunk, so it is computed once and amortized across every request that links the chunk.

At link time, \acnym embeds the query once and as a whole with the same bi-encoder, so relevance reflects every clause of a multi-part request rather than any single reference token. It then scores each cached chunk by the cosine similarity $s_c = \cos(\mathbf{e}_q, \mathbf{e}_c)$, in the manner of dense retrieval~\cite{karpukhin2020dpr}. Note that the ranking cost is one small encoder forward over the query, tens to low hundreds of tokens in our workloads, plus $C$ dot products of width $d$: linear in the number of chunks and independent of the prompt length $L$. Among the ranking signals we compared (\Cref{sec:eval-abl}), the bi-encoder gives the highest quality and is the only one whose document side can be precomputed at compile time. Our implementation computes chunk embeddings at link time and charges them to TTFT (\Cref{sec:impl}). Compile-time placement is the intended deployment and only lowers the online cost we report.

\subsection{Budgeted Dropping and Order-Preserving Assembly}
\label{sec:drop}

\begin{algorithm}[t]
\caption{\acnym link-time selection and repair}
\label{alg:select}

\begin{algorithmic}[1]
\Require
prompt segmented as $[\,h\,][\,c_1,\dots,c_n\,][\,q\,]$: instruction head $h$, compiled chunks $c_1,\dots,c_n$ in prompt order with retained lengths $\ell_1,\dots,\ell_n$, and query $q$; keep budget $\rho$, repair window $k$

\Ensure
assembled token sequence $A$ and repair set $R$. Tokens of $A$ outside $R$ reuse their compiled KV; tokens in $R$ are recomputed under correct global positions.

\Statex
\Statex \Comment{\textbf{1. Rank chunks by query relevance}}
\State $\mathbf{e}_q \gets \mathrm{Embed}(q)$;\; $\mathbf{e}_{c_i} \gets \mathrm{Embed}(c_i)$ for all $i$ \Comment{$O(nd)$}
\State $s_i \gets \cos(\mathbf{e}_q,\mathbf{e}_{c_i})$;\; $\pi \gets$ indices by decreasing $s_i$

\Statex
\Statex \Comment{\textbf{2. Fill the keep budget in rank order}}
\State $B \gets \rho \sum_{i=1}^{n} \ell_i$;\; $S \gets \emptyset$;\; $u \gets 0$

\For{each $i \in \pi$}
    \If{$u \ge B$}
        \State \textbf{break}
    \EndIf
    \State $S \gets S \cup \{(i,\ \min(\ell_i,\, B-u))\}$ \Comment{last admitted chunk is truncated}
    \State $u \gets \min(B,\, u + \ell_i)$
\EndFor

\Statex
\Statex \Comment{\textbf{3. Assemble and mark repair tokens in one pass}}
\State $A \gets [\,h\,]$;\; $R \gets \emptyset$

\For{each $(i,\lambda) \in S$ in increasing $i$}
    \State $R \gets R \cup \{|A|,\dots,|A|+\min(k,\lambda)-1\}$
    \State append the first $\lambda$ tokens of $c_i$ to $A$
\EndFor

\State $R \gets R \cup \{|A|,\dots,|A|+|q|-1\}$;\; append $q$ to $A$
\State \Return $(A,R)$
\end{algorithmic}
\end{algorithm}

\acnym turns scores into an assembly with a single parameter, the keep budget $\rho$, expressed as a \emph{fraction of the prompt's document tokens} rather than as a token count. Given ranked chunks with lengths $\ell_1,\dots,\ell_n$, it admits chunks in descending score until the budget $\rho \sum_j \ell_j$ is exhausted, truncating the final chunk to the room remaining, then assembles the selected chunks in their original relative order (\Cref{alg:select}). The query chunk is always kept and always recomputed, because its KV states are request-dependent. The survivors in original order form the \emph{compacted sequence}, and their KV, together with the query's, is the request's \emph{resident cache}. Three properties follow. \textbf{(a) whole chunks, up to the budget:} selection admits whole chunks, which aligns the unit of selection with the unit of caching so that a dropped chunk is simply not loaded; the budget is a hard cap, so the last admitted chunk is truncated to the room remaining. \textbf{(b) order is preserved:} the compacted sequence is a compaction of the original rather than a permutation, so \acnym adds no positional error beyond the staleness repair already targets. \textbf{(c) budget as a share:} our workloads differ by \CPPromptLenRatio$\times$ in mean prompt length, so a fixed token count represents very different shares of each prompt (\Cref{sec:eval-budget}). All experiments use $\rho = 0.4$ unless otherwise stated.

\subsection{Repairing the Survivors}
\label{sec:within-chunk}

The chunk-level ranking and dropping of \Cref{sec:rank,sec:drop} remove dilution but not staleness: the survivors were still compiled at local position zero. \acnym therefore repairs the assembled survivors, and only them, with a leading-window rule inspired by EPIC's boundary recomputation~\cite{hu2025epic}. For each selected chunk, it recomputes the chunk's first $k=128$ tokens under the chunk's correct global position in the compacted sequence. We deliberately keep this rule structural rather than content-adaptive. Once dilution is removed, the residual staleness that still matters is concentrated at chunk boundaries, which is exactly where the fixed window spends its budget, and choosing the repair set by content instead does not improve quality (\CPDAblContentRepairPts{} points, \Cref{sec:eval-abl}). \acnym therefore makes its only content-dependent decision at the chunk level, admission, and leaves token-level repair structural.

\label{sec:link-forward}
The compacted sequence $A$ and repair set $R$ are passed to the KVLink sparse recomputation path~\cite{hu2025epic}. At each layer, the system applies RoPE using the tokens' correct global positions in the compacted sequence, recomputes Q/K/V only for positions in $R$, lets those positions attend over the resident cache, and writes the fresh KV entries back into it. Query prefill and decoding then proceed over the same resident cache.

\noindent\textbf{Head-only trimming (\acnymht).}
\label{sec:qt}
For deployments where resident KV is the binding constraint, \acnym exposes a second operating point that applies the same principle within survivors. \acnymht{} keeps only the leading half of each surviving chunk's KV, the head-trimmed window that link-time repair has just refreshed, and drops the remainder before query prefill. This halves the resident cache again, to \CPKvShareWfiftyOfFr\% of the full context, at a measurable quality cost (\Cref{sec:eval-limits}).

\subsection{Complexity and Storage Analysis}
\label{sec:complexity}

\begin{table}[t]
\centering\small\setlength{\tabcolsep}{2.5pt}
\caption{Complexity of PIC link algorithms. $L$ = prompt length; $C$ = chunks; $k$ = boundary window; $r$ = CacheBlend recompute fraction; $d$ = embedding width; $\rho$ = keep budget; $C_S \approx \rho C$ = surviving chunks; $N_\ell$ = layers.}
\label{tab:complexity}
\begin{tabular}{@{}llll@{}}
\toprule
Algorithm & Selection & Link forward & Resident KV \\
\midrule
EPIC & $O(1)$ & $O(kCLN_\ell)$ & $L$ \\
CacheBlend & $O(L^2)$ & $O(rL^2N_\ell)$ & $L$ \\
\acnym & $O(Cd)$ & $O(kC_S\rho LN_\ell)$ & $\rho L$ \\
\bottomrule
\end{tabular}
\end{table}

\acnym selection is $O(Cd)$: one query embedding of fixed cost and one dot product per cached chunk. It never reads the cached KV tensors and never runs the served model, so it avoids CacheBlend's $O(L^2)$ first-layer attention pass. Its only request-dependent input is the query text, at most a few kilobytes, against \CPBytesPerTokLlama{} bytes of KV for every context token it decides about. \acnym's link-forward cost is EPIC's applied to the survivors: $k$ recomputed tokens per surviving chunk, each attending over the resident cache of length $\rho L$, so both factors shrink by roughly $\rho$, and resident KV falls from $L$ to $\rho L$ document tokens (\Cref{tab:complexity}). The only persistent state added is one $d$-dimensional embedding per chunk, under 1\,KB for $d=384$ in half precision against \CPBytesPerTokLlama{} bytes of KV per token on Llama-3.1-8B, below $10^{-4}$ of the compiled store.

\subsection{System Implementation}
\label{sec:impl}

We implement \acnym on a fork of vLLM~0.7.0~\cite{kwon2023vllm} extended with EPIC's KVLink recomputation engine~\cite{hu2025epic}. The additions cover chunk ranking, order-preserving sequence compaction, and the accounting that charges selection inside the measured window, while the repair path stays structural. \acnym exposes three logical interfaces on top of vLLM:
\begin{itemize}[leftmargin=*,topsep=2pt,itemsep=1pt]
\item \texttt{compile(chunk\_ids, LLM)} $\rightarrow$ \texttt{kvs, embs}: prefill each immutable chunk independently from position zero and store its KV cache as in EPIC, plus the bi-encoder embedding of the chunk text (\Cref{sec:compile}).
\item \texttt{select(embs, query, $\rho$, $k$)} $\rightarrow$ \texttt{assembly, kvlink}: run \Cref{alg:select} and return the surviving chunk IDs in original order and the sorted repair positions in the compacted sequence. No LLM forward pass is required.
\item \texttt{link(assembly, kvlink, ids, LLM)}: load only the survivors' caches in order, run the KVLink sparse recomputation on \texttt{kvlink}, prefill the query, and decode (\Cref{sec:link-forward}).
\end{itemize}
Ranking time is included in every latency number we report, with retrieval running inside the timed window for every latency result (\Cref{sec:eval-ttft}). Every reported accuracy and latency number comes from the same runs under exclusive GPU access.

%% file: 4-evaluation.tex
\section{Evaluation}
\label{sec:eval}

\subsection{Research Questions}
\label{sec:rq}

We organize our evaluation around four questions. \textbf{RQ1}: Does \acnym improve the latency--quality tradeoff over prior PIC link engines? \textbf{RQ2}: Does the quality gain come from relevance-based selection, or from shortening the context alone? \textbf{RQ3}: How much context should be dropped, and how sensitive is the result to the keep threshold? \textbf{RQ4}: How much of the gain comes from removing dilution by dropping and how much from repairing staleness, and on which workloads could selective reuse fail?

\subsection{Experimental Setup}
\label{sec:setup}

All experiments run on one NVIDIA A100-80GB GPU under exclusive access, on the vLLM/KVLink stack of \Cref{sec:impl}.

\textbf{Models.} Following EPIC's setting~\cite{hu2025epic}, we evaluate Mistral-7B-Instruct-v0.2~\cite{jiang2023mistral} (sliding-window attention), Llama-3.1-8B-Instruct~\cite{dubey2024llama3} (grouped-query attention), and Yi-Coder-9B-Chat~\cite{young2024yi} (full multi-head attention).

\textbf{Workloads.} We evaluate on \CPNumDatasets{} workloads in three families, six of them from LongBench~\cite{bai2024longbench}. The \emph{primary} family is four question-answering tasks scored by LongBench's QA-F1: 2WikiMQA~\cite{ho2020wikimqa} and HotpotQA~\cite{yang2018hotpotqa} for multi-hop QA, MuSiQue~\cite{trivedi2022musique} for compositional multi-hop QA, and a synthetic Needle-in-a-Haystack probe~\cite{kamradt2024needle} that plants one answer-bearing chunk among distractors. QA-F1 is token-level F1 between the generated and gold answers after lowercasing and removing punctuation and articles, so an answer of ``The AssertionError.'' scores 1.0 against the gold ``AssertionError'' rather than 0. Because these four share the same metric, every pooled number in this paper is over their \CPNumPrimaryCells{} dataset$\times$model cells. The \emph{retrieval} family is PassageRetrieval, scored by retrieval accuracy. The \emph{summarization} family is SAMSum~\cite{gliwa2019samsum} and MultiNews~\cite{fabbri2019multi}, scored by ROUGE-L and included to show where selective reuse should fail. Each workload contributes 200 test cases, for \CPNumCells{} cells in total. Paired analyses keep only the requests that both arms scored, which leaves \CPDOursVsRandN{} paired requests in the pooled primary analysis. Every supporting document, passage, or dialogue is compiled as its own chunk, giving \CPChunksMultiNews--\CPChunksSAMSum{} chunks per prompt, and the query follows the documents in every prompt, as in EPIC.

\textbf{Baselines.} We compare against Full Recompute (FR), which performs full prefill with correct global positions; \NoRepair (NR), which concatenates compiled KV caches without repair; EPIC~\cite{hu2025epic} with $k \in \{32, 64, 128, 256\}$, of which EPIC-128 is the strongest; CacheBlend-15~\cite{yao2025cacheblend}, which recomputes the top 15\% of tokens by KV-state deviation; a \emph{drop-and-prefill} baseline that drops prompt text with the same dense retriever before a standard prefill, representing prompt compression such as LongLLMLingua's coarse stage~\cite{jiang2024longllmlingua}, configured with the same dense retriever at whole-chunk granularity under an absolute \datanum{1280}-token budget and then prefilled exactly, with no cache reuse; and a \emph{matched random control} that uses \acnym's assembly, budget, repair, and query handling but selects chunks uniformly at random. Unless otherwise stated, \acnym uses $\rho = 0.4$ and $k = 128$.

\textbf{Metrics and statistics.} Quality is reported per method as a share of FR and, for contrasts, as paired differences in metric points. Latency is single-request TTFT with the ranking cost charged, as in \Cref{sec:impl}. Resident KV is the per-request document-side KV held in GPU memory, in MB. No method changes the size of the compiled store. All comparisons are \emph{paired} on the same request, and 95\% bootstrap intervals resample \emph{cells rather than requests}, because an arm is chosen for a whole dataset$\times$model cell and its requests are not independent observations. The pooled contrast resolves about \CPMdePooledPts{} QA-F1 points and a single cell about \CPMdePerCellPts{}, so inference rests on pooled contrasts while per-cell results describe heterogeneity. A contrast is significant when its interval excludes zero.

\subsection{Overall TTFT--Quality Tradeoff}
\label{sec:eval-main}

\begin{table}[t]
\centering\small
\caption{Primary-family trade-off across four question-answering workloads and three models. Quality and KV are shares of FR; TTFT is speedup over FR.}
\label{tab:main}
\begin{tabular*}{\columnwidth}{@{\extracolsep{\fill}}lrrr@{}}
    \toprule
    method & QA-F1 & TTFT & KV \\
    & (\% FR) & speedup & (\% FR) \\
    \midrule
    Full recompute   & \CPRetentionFrOfFr         & \CPSpeedupFrOverFr$\times$         & \CPKvShareFrOfFr \\
    \NoRepair        & \CPRetentionNoRepairOfFr   & \CPSpeedupNoRepairOverFr$\times$   & \CPKvShareNoRepairOfFr \\
    CacheBlend-15    & \CPRetentionCacheBlendOfFr & \CPSpeedupCacheBlendOverFr$\times$ & \CPKvShareCacheBlendOfFr \\
    EPIC-128         & \CPRetentionEpicOfFr       & \CPSpeedupEpicOverFr$\times$       & \CPKvShareEpicOfFr \\
    Random control   & \CPRetentionRandOfFr       & \CPSpeedupRandOverFr$\times$       & \CPKvShareRandOfFr \\
    \midrule
    \textbf{\acnym}  & \textbf{\CPRetentionOursOfFr} & \textbf{\CPSpeedupOursOverFr$\times$}
                     & \textbf{\CPKvShareOursOfFr} \\
    \acnymht{}       & \CPRetentionWfiftyOfFr     & \CPSpeedupWfiftyOverFr$\times$     & \CPKvShareWfiftyOfFr \\
    \bottomrule
  \end{tabular*}
\end{table}

\begin{figure}[t]
\centering
\includegraphics[width=\columnwidth]{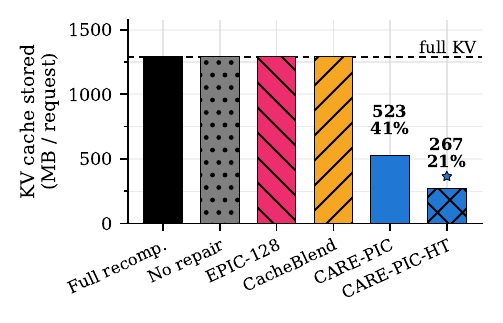}
\caption{Resident KV per request. Only budgeted selection reduces the full-context footprint.}
\label{fig:storage}
\end{figure}

\begin{figure}[t]
\centering
\includegraphics[width=\columnwidth]{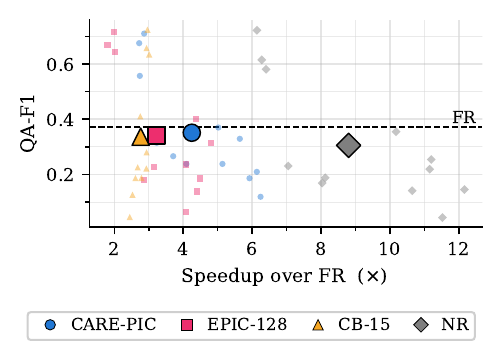}
\caption{Quality--TTFT trade-off on primary workloads. Small markers are individual workload--model pairs; large markers are method means. \NoRepair{} is the cost floor.} \Description{Scatter of qa\_f1 against speedup over full recompute for four methods across four question-answering workloads and three models.}
\label{fig:tradeoff}
\end{figure}

For RQ1, \Cref{tab:main} summarizes the pooled primary results, \Cref{fig:tradeoff} plots the per-cell latency--quality tradeoff, and \Cref{fig:storage} shows resident KV per request.

\textbf{\acnym is the only link engine that reduces resident KV, and it does so at matched quality.} \NoRepair, CacheBlend-15, and EPIC-128 all retain the full assembled cache of \CPKvMbRowEpic\,MB per request, and the drop-and-prefill arm re-materializes the same amount. \acnym holds \CPKvMbRowOurs\,MB, or \CPKvShareOursOfFr\% of the full context, because unselected chunks are never assembled. At this footprint it preserves \CPRetentionOursOfFr\% of FR QA-F1, against \CPRetentionEpicOfFr\% for EPIC-128 and \CPRetentionCacheBlendOfFr\% for CacheBlend-15, and the paired difference from EPIC-128 is \CPDOursVsEpicPts{} points (95\% CI \CPDOursVsEpicPtsLo{} to \CPDOursVsEpicPtsHi), so \acnym does not trade quality for its latency and memory gains.

\textbf{\acnym dominates prior repair engines on latency.} \acnym's \CPSpeedupOverFr$\times$ speedup over FR exceeds EPIC-128's \CPSpeedupEpicOverFr$\times$ and CacheBlend-15's \CPSpeedupCacheBlendOverFr$\times$, a \CPTtftCutVsEpic\% TTFT reduction relative to EPIC-128 with the ranker's cost included: admission before assembly removes the dropped chunks' share of both the repair work and every downstream attention pass.

\textbf{\NoRepair is faster but not competitive.} NR is \CPSpeedupNoRepairOverFr$\times$ faster than FR because it neither repairs nor ranks, but it recovers only \CPRetentionNoRepairOfFr\% of FR quality, \CPDNoRepairVsEpicPts{} points below EPIC-128, and still holds the full-context cache.

\subsection{Relevance Drives the Selection Gain}
\label{sec:eval-control}

To answer RQ2, we separate the two things dropping does: it shortens the prompt, and it changes which text the model reads. The \emph{matched random control} of \Cref{tab:main} uses an identical budget, assembly, repair rule, and query handling, and differs from \acnym only in selecting chunks at random.

\textbf{Shortening alone hurts, and relevance-based selection more than recovers the loss.} Discarding \datanum{60\%} of the assembled context at random changes pooled QA-F1 by \CPDRandVsEpicPts{} points relative to EPIC-128 (95\% CI \CPDRandVsEpicPtsLo{} to \CPDRandVsEpicPtsHi) across \CPDRandVsEpicK{} cells. At the same budget, assembly, and repair, relevance-based selection gains \CPDOursVsRandPts{} points over that random control (95\% CI \CPDOursVsRandPtsLo{} to \CPDOursVsRandPtsHi), and the interval remains above zero after all \CPLooOursVsRandOf{} leave-one-cell-out deletions. Because the contrast changes only the ranking signal, it isolates relevance: the recovered quality comes from retaining the right chunks, not from reading fewer.

\textbf{Reusing compiled chunks after selection beats dropping the text and prefilling.} The drop-and-prefill baseline retains \CPRetentionDensePruneOfFr\% of FR quality, \CPDDensePruneVsEpicPts{} points below EPIC-128. \acnym exceeds it by \CPDOursVsDensePrunePts{} points (95\% CI \CPDOursVsDensePrunePtsLo{} to \CPDOursVsDensePrunePtsHi) at \CPKvShareOursOfFr\% of its resident KV.

\subsection{TTFT Analysis}
\label{sec:eval-ttft}

\begin{figure*}[t]
\centering
\includegraphics[width=\textwidth]{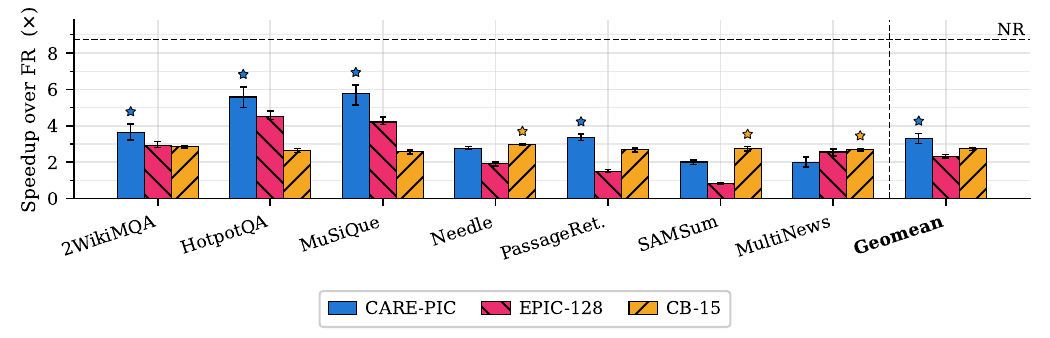}
\caption{TTFT speedup over full recompute. Bars are geometric means across models; whiskers span model-level values. \NoRepair{} is the cost floor.}
\label{fig:speedup}
\end{figure*}

For the latency half of RQ1, \Cref{fig:speedup} breaks TTFT speedup down by workload.

\textbf{\acnym avoids CacheBlend's bottleneck and shrinks EPIC's repair cost.} CacheBlend-15 achieves only a \CPSpeedupCacheBlendOverFr$\times$ speedup over FR because its first-layer forward still performs full-prompt attention before repair, whereas \acnym's $O(Cd)$ ranking runs no layer of the served model. EPIC-128 recomputes a 128-token window for every chunk over the full assembled cache. \acnym repairs only the survivors, each over a cache \CPKvShareOursOfFr\% as long, so both factors of the link-forward cost in \Cref{tab:complexity} shrink together and pooled TTFT falls from \CPTtftEpic\,s to \CPTtftOurs\,s.

\textbf{Repair cost follows chunk count, not prompt length.} Because EPIC-128 recomputes a fixed window for every chunk, its repair volume grows with the number of chunks: \CPRepairShareHotpotQA\% of the prompt on HotpotQA, but \CPRepairShareSAMSum\% on SAMSum, whose prompts hold \CPChunksSAMSum{} short dialogues. There EPIC-128 falls below FR (\CPSpeedupEpicSAMSum$\times$), while \acnym{} exceeds FR on all \CPNumDsOursFasterFr{} workloads because selection reduces the chunk count before repair runs.

\textbf{Ranking is the dominant remaining overhead.} The ranker costs \CPSelectSeconds\,s on average (\CPSelectMin--\CPSelectMax\,s across workloads), \CPSelectShareOfTtft\% of \acnym's TTFT, because the implementation embeds chunk text at link time. Without it, the link forward and query prefill take \CPTtftLinkOurs\,s, against EPIC-128's \CPTtftLinkEpic\,s and NR's \CPTtftNoRepair\,s. The ranker's cost is inside every latency number we report, so each is a lower bound: with compile-time chunk embeddings (\Cref{sec:compile}) the same measurements give \CPSpeedupOursLinkOnly$\times$ over FR rather than \CPSpeedupOursOverFr$\times$.

\acnym achieves a higher speedup than EPIC-128 on six of the seven workloads (\Cref{fig:speedup}). The exception is MultiNews, whose prompts contain only \CPChunksMultiNews{} chunks on average, so whole-chunk dropping has little room to act and the ranking cost is not amortized.

\subsection{Generation Quality by Workload}
\label{sec:eval-quality}

\begin{figure*}[t]
\centering
\includegraphics[width=\textwidth]{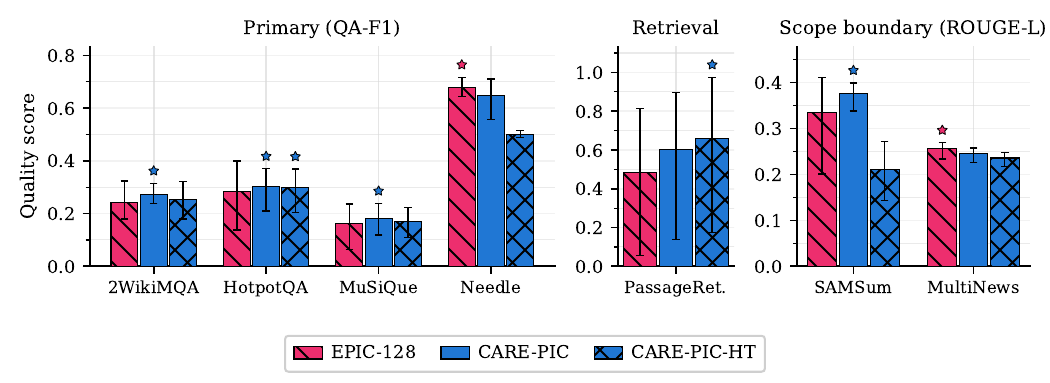}
\caption{Quality by task family. Bars average three models; whiskers show their range, not statistical significance. Metrics differ across families and are not pooled.}
\label{fig:families}
\end{figure*}

For the workload half of RQ4, \Cref{fig:families} shows quality per workload, averaged over the three models, and \Cref{fig:speedup} the corresponding latency.

\textbf{Multi-hop QA.} \acnym's point estimate exceeds EPIC-128's on all three multi-hop tasks, by \CPDsTwoWikiPts{} points on 2WikiMQA, \CPDsHotpotQAPts{} on HotpotQA, and \CPDsMuSiQuePts{} on MuSiQue, the one interval that excludes zero. On these workloads \CPIrrelChunksHotpotQA--\CPIrrelChunksMuSiQue\% of assembled chunks carry no answer string, and dropping them lets the model spend attention on the supporting passages.

\textbf{Retrieval.} PassageRetrieval is the cleanest test of chunk admission: \CPIrrelChunksPassageRet\% of its \CPChunksPassageRet{} passages are irrelevant and the task is to name the one that matches. \acnym gains \CPDsPassageRetPts{} points over EPIC-128, the largest of any workload, because dropping distractors removes exactly the passages that compete for attention.

\textbf{Needle-in-a-Haystack.} Needle is the one primary task where \acnym's point estimate falls below EPIC-128's (\CPDsNeedlePts{} points, 95\% CI \CPDsNeedlePtsLo{} to \CPDsNeedlePtsHi), which \Cref{sec:eval-limits} traces to whole-chunk granularity. Against the matched random control it gains \CPDOursVsRandHeldOutQaPts{} points (95\% CI \CPDOursVsRandHeldOutQaPtsLo{} to \CPDOursVsRandHeldOutQaPtsHi), its widest margin of any primary workload.

\textbf{Summarization.} Summarization needs sustained attention across the whole input, so it is where dropping should fail. On SAMSum, whose prompts contain \CPChunksSAMSum{} short dialogues, \acnym still improves ROUGE-L by \CPDsSAMSumPts{} points (wide interval). On MultiNews, whose prompts hold only \CPChunksMultiNews{} long articles that all contribute to the summary, \acnym changes ROUGE-L by \CPDsMultiNewsPts{} points, a small but consistent cost: when every chunk is evidence there is nothing to drop, and a serving system should disable selection or raise $\rho$.

\begin{table}[t]
\centering\small
\caption{Keep-budget trade-off across the three LongBench multi-hop QA workloads and three models. Quality is relative to FR; differences from EPIC-128 are QA-F1 points.}
\label{tab:budget}
\begin{tabular*}{\columnwidth}{@{\extracolsep{\fill}}lrrr@{}}
    \toprule
    keep & QA-F1 & TTFT & $\Delta$ EPIC \\
    budget & (\% FR) & speedup & (points) \\
    \midrule
    25\% & \CPRetentionRTwentyFiveOfFr & \CPSpeedupRTwentyFiveOverFr$\times$ & \CPDRTwentyFivePts \\
    35\% & \CPRetentionRThirtyFiveOfFr & \CPSpeedupRThirtyFiveOverFr$\times$ & \CPDRThirtyFivePts \\
    \textbf{40\%} & \textbf{\CPRetentionRFortyOfFr} & \textbf{\CPSpeedupRFortyOverFr$\times$} & \textbf{\CPDRFortyPts} \\
    45\% & \CPRetentionRFortyFiveOfFr & \CPSpeedupRFortyFiveOverFr$\times$ & \CPDRFortyFivePts \\
    50\% & \CPRetentionRFiftyOfFr & \CPSpeedupRFiftyOverFr$\times$ & \CPDRFiftyPts \\
    65\% & \CPRetentionRSixtyFiveOfFr & \CPSpeedupRSixtyFiveOverFr$\times$ & \CPDRSixtyFivePts \\
    \bottomrule
  \end{tabular*}
\end{table}

\begin{figure}[t]
\centering
\includegraphics[width=\columnwidth]{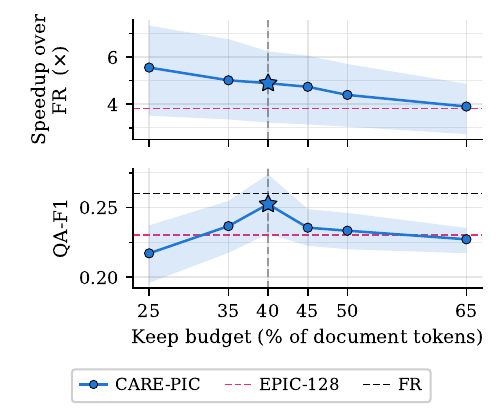}
\caption{LongBench multi-hop QA keep-budget sweep. The \datanum{40\%} point maximizes measured quality; shading shows the 95\% CI.} \Description{Two stacked panels sharing an x-axis of keep budget: speedup over full recompute above, qa\_f1 below.}
\label{fig:sweep}
\end{figure}

\subsection{How Much to Drop}
\label{sec:eval-budget}

For RQ3, we sweep the keep budget $\rho$ on the nine cells formed by the three LongBench multi-hop QA workloads and three models (\Cref{tab:budget}, \Cref{fig:sweep}).

\textbf{The operating point is an interior optimum.} Quality peaks at $\rho=0.4$ and falls on both sides, while cost rises monotonically with $\rho$. At \datanum{40\%}, \acnym preserves \CPRetentionRFortyOfFr\% of FR QA-F1 on these cells and exceeds EPIC-128 by \CPDRFortyPts{} points (95\% CI \CPDRFortyPtsLo{} to \CPDRFortyPtsHi). Keeping less discards supporting passages, and keeping more re-admits distractors and converges toward EPIC-128. Neighboring intervals overlap, so the optimum is a broad region rather than a tuned threshold, and it matches the measured answer-bearing share: \CPRelevantTokensMin--\CPRelevantTokensMax\% of tokens are potentially relevant on these workloads (\Cref{sec:dilution}), and \datanum{40\%} is the smallest tested budget that covers it. We sweep $\rho$ on the three LongBench multi-hop QA datasets because multi-hop questions need evidence from more than one chunk, which is the demanding case for a keep budget, and because they share a single scorer so the argmax is well-defined.

\textbf{The budget must be written as a share.} Absolute settings of \datanum{2560} and \datanum{5120} tokens appear \datanum{2$\times$} apart, but they are similar prompt shares of \datanum{36\%} and \datanum{31\%}, because mean prompt length differs by \CPPromptLenRatio$\times$ across workloads. A budget set in tokens therefore does not carry across them; one set as a share does.

\subsection{Ablation Study}
\label{sec:eval-abl}

For RQ4, we ablate the two decisions \acnym makes on the same nine cells at a matched \datanum{25\%} budget: the ranking signal, which governs how dilution is removed, and the repair rule, which governs how staleness is repaired. Every variant changes exactly one component.

\textbf{The ranking signal must come from outside the model.} Replacing the dense bi-encoder with the served model's own $q{\cdot}k$ attention scores over its cached keys changes QA-F1 by \CPDAblQkPts{} points although it is the cheapest option (\CPSpeedupAblQk$\times$ vs.\ \CPSpeedupRTwentyFive$\times$ speedup). A cross-encoder reranker changes QA-F1 by \CPDAblRerankPts{} points while adding online cost, so joint encoding buys nothing at this budget.

\textbf{After selection, structural repair is sufficient.} Content-chosen repair, which picks the repair positions within each survivor by content salience rather than by position, changes QA-F1 by \CPDAblContentRepairPts{} points at the same TTFT. A shorter $k=32$ window and no document repair give lower point estimates at slightly lower cost. None of the three intervals excludes zero, which is the finding: once dilution is removed, the staleness that still matters is concentrated at chunk boundaries, and the structural rule already spends its budget there. Against the \CPDOursVsRandPts{}-point random-control contrast of \Cref{sec:eval-control}, the \CPDAblNoRepairPts{}-point cost of no repair answers the first half of RQ4: after dropping, removing dilution accounts for most of the gain and repairing staleness for a smaller share.

\begin{figure}[t]
\centering
\includegraphics[width=\columnwidth]{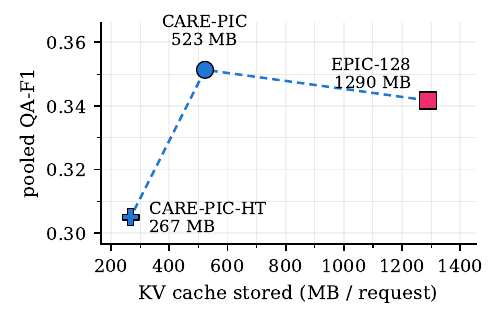}
\caption{Resident-KV/quality frontier. Head-only trimming extends the frontier to \CPKvShareWfiftyOfFr\% of full-context KV.}
\label{fig:frontier}
\end{figure}

\subsection{Model and Workload Sensitivity}
\label{sec:eval-limits}

\textbf{Whole-chunk budgeting exposes a granularity tradeoff.} On Needle the gold chunk is short, so a whole-chunk budget spends most of its capacity on distractors, and the ranker's 512-token truncation blurs near-identical filler chunks (\Cref{fig:families}).

\noindent\textbf{Head-only trimming adds a memory-optimized operating point.} \acnymht keeps only the head of each surviving chunk (\Cref{sec:qt}) and halves the resident cache again, to \CPKvMbRowWfifty\,MB (\CPKvShareWfiftyOfFr\% of the full context), at a QA-F1 change of \CPDWfiftyVsOursPts{} points relative to \acnym and \CPDWfiftyVsEpicPts{} relative to EPIC-128, a second point on the quality--storage frontier (\Cref{fig:frontier}).

%% file: 5-related.tex
\section{Limitations}
\label{sec:limitations}

\acnym keeps or drops whole compiled chunks, so it inherits the chunking policy that produced the cache, and when the answer-bearing text is a small part of a long chunk, as on Needle, a whole-chunk budget spends most of its capacity on filler. It also assumes that most assembled context is dispensable. Where every chunk is evidence, as on MultiNews, dropping has a small but consistent cost, and a per-request policy that detects this case is future work.

The drop stage is query-conditioned by design. Without an informative query, as in speculative pre-linking, the system sets $\rho=1$ and degrades exactly to EPIC-128. In multi-turn sessions admission is recomputed each turn, but a changed survivor set shifts global positions, so the previous turn's repaired windows cannot be reused as a linked-prompt prefix the way a fixed assembly's could. Admission hysteresis, which keeps the previous survivors unless a chunk is displaced by a clear margin, would preserve most of the linked cache and is future work.

All latency results are single-request TTFT with the ranking cost charged. We do not measure decode, although a smaller resident KV shortens every decode step's cache read, nor throughput under batching~\cite{patel2024splitwise,zhong2024distserve}.

\section{Related Work}
\label{sec:related}

\subsection{Position-Independent and Modular KV Reuse}

EPIC~\cite{hu2025epic} introduced the compile-link abstraction for PIC and showed that boundary recomputation recovers much of the quality lost by unrepaired concatenation; CacheBlend~\cite{yao2025cacheblend} made repair selection data-adaptive at the cost of a forward pass; CacheSlide~\cite{liu2026cacheslide} changes how chunks are compiled to reduce positional reconstruction error. PromptCache~\cite{gim2024promptcache}, CacheGen~\cite{liu2024cachegen}, RAGCache~\cite{jin2024ragcache}, ArkVale~\cite{chen2024arkvale}, and Pensieve~\cite{yu2025pensieve} explore other points in this space. These engines take the assembled chunk set as given; \acnym first chooses which chunks to assemble and then repairs the survivors with a prefix rule inspired by EPIC's.

\subsection{Context Selection and Compression}

There is a line of prior work on context selection and pruning, within caching and outside it. Within a single request, Superposition Prompting~\cite{merth2024superposition} encodes retrieved documents independently and prunes irrelevant paths at inference time, and APE~\cite{yang2025ape} and Block-Attention~\cite{sun2024blockattention} encode blocks independently and re-align them at query time. All three re-encode per request rather than reusing a cache. Outside caching, prompt compression decides what to feed the model in the first place: LLMLingua~\cite{jiang2023llmlingua} removes low-information tokens under a budget, the coarse stage of LongLLMLingua~\cite{jiang2024longllmlingua} ranks whole documents against the query to a ratio budget, RECOMP~\cite{xu2024recomp} trains compressors for RAG pipelines, and cross-encoder reranking~\cite{nogueira2019passagererank} chooses which retrieved passages survive~\cite{lewis2020rag}. A more recent line makes the \emph{repair} decision query-aware. ProphetKV~\cite{wang2026prophetkv} and QCFuse~\cite{yan2026qcfuse} choose the tokens to recompute from the query's attention over the context, and CacheClip~\cite{yang2025cacheclip} from a small auxiliary predictor. All three spend the query on the repair budget and need a query-to-context pass before recomputation.

None of these selects among chunks whose KV is already compiled and shared across requests. \acnym spends the query on \emph{admission} among such chunks, so discarding compacts a compiled cache rather than deciding what to encode, and it never runs the served model to select. Once dilution is removed, a content-chosen repair set gains nothing (\Cref{sec:eval-abl}). Its ranking signal is inspired by dense retrieval~\cite{karpukhin2020dpr} and carried by a MiniLM bi-encoder~\cite{reimers2019sentencebert}. At a matched budget it beats both the served model's own attention and a cross-encoder reranker, and selecting within a compiled cache recovers more quality than pruning the text and prefilling from scratch (\Cref{sec:eval-control}).

\subsection{KV-Cache Reduction and LLM Serving Systems}

Eviction and retention systems such as H2O~\cite{zhang2023h2o}, Scissorhands~\cite{liu2024scissorhands}, StreamingLLM~\cite{xiao2024streamingllm}, and Quest~\cite{tang2024quest} decide which cache entries remain available during decoding. \acnym discards cached entries, which resembles eviction, but eviction removes entries during decode because the cache does not fit, whereas \acnym drops at link time because keeping the context dilutes attention. Serving systems such as Orca~\cite{yu2022orca}, vLLM~\cite{kwon2023vllm}, SGLang~\cite{zheng2024sglang}, DistServe~\cite{zhong2024distserve}, Splitwise~\cite{patel2024splitwise}, and Mooncake~\cite{qin2025mooncake} are complementary; \acnym's resident-KV reduction gives them more room for batching and placement.

%% file: 6-conclusion.tex
\section{Conclusion}
\label{sec:conclusion}

This paper proposed \acnym, a link-time engine for position-independent KV cache reuse that decides which cached chunks to reuse before repairing them: it drops whole chunks, then repairs only the survivors at the token level, removing both issues in one link step and shrinking the resident cache to the selected context. Across our primary four question-answering workloads on three models, \acnym preserves \CPRetentionOursOfFr\% of full-recompute QA-F1 at a \CPSpeedupOverFr$\times$ TTFT speedup and \CPKvShareOursOfFr\% of full-context KV, \CPTtftCutVsEpic\% lower TTFT than EPIC-128 at matched quality.

%% file: references.bib
@inproceedings{yao2025cacheblend,
  title={Cacheblend: Fast large language model serving for rag with cached knowledge fusion},
  author={Yao, Jiayi and Li, Hanchen and Liu, Yuhan and Ray, Siddhant and Cheng, Yihua and Zhang, Qizheng and Du, Kuntai and Lu, Shan and Jiang, Junchen},
  booktitle={Proceedings of the twentieth European conference on computer systems},
  pages={94--109},
  year={2025}
}

@inproceedings{hu2025epic,
  author    = {Hu, Junhao and Huang, Wenrui and Wang, Weidong and Wang, Haoyi and Hu, Tiancheng and Zhang, Qin and Feng, Hao and Chen, Xusheng and Shan, Yizhou and Xie, Tao},
  title     = {{EPIC}: Efficient Position-Independent Caching for Serving Large Language Models},
  booktitle = {Proceedings of the 42nd International Conference on Machine Learning (ICML)},
  year      = {2025},
  series    = {PMLR},
  volume    = {267},
}

@inproceedings{liu2026cacheslide,
  title={CacheSlide: Unlocking Cross Position-Aware KV Cache Reuse for Accelerating LLM Serving},
  author={Liu, Yang and Gu, Yunfei and Zhang, Liqiang and Wu, Chentao and Xue, Guangtao and Li, Jie and Guo, Minyi and Hu, Junhao and Meng, Jie},
  booktitle={24th USENIX Conference on File and Storage Technologies (FAST 26)},
  pages={83--99},
  year={2026}
}

@inproceedings{kwon2023vllm,
  author    = {Kwon, Woosuk and Li, Zhuohan and Zhuang, Siyuan and Sheng, Ying and Zheng, Lianmin and Yu, Cody Hao and Gonzalez, Joseph and Zhang, Hao and Stoica, Ion},
  title     = {Efficient Memory Management for Large Language Model Serving with {PagedAttention}},
  booktitle = {Proceedings of the 29th ACM Symposium on Operating Systems Principles (SOSP)},
  pages     = {611--626},
  year      = {2023},
}

@article{zheng2024sglang,
  title={Sglang: Efficient execution of structured language model programs},
  author={Zheng, Lianmin and Yin, Liangsheng and Xie, Zhiqiang and Sun, Chuyue and Huang, Jeff and Yu, Cody H and Cao, Shiyi and Kozyrakis, Christos and Stoica, Ion and Gonzalez, Joseph E and others},
  journal={Advances in neural information processing systems},
  volume={37},
  pages={62557--62583},
  year={2024}
}

@inproceedings{yu2022orca,
  title={Orca: A distributed serving system for $\{$Transformer-Based$\}$ generative models},
  author={Yu, Gyeong-In and Jeong, Joo Seong and Kim, Geon-Woo and Kim, Soojeong and Chun, Byung-Gon},
  booktitle={16th USENIX symposium on operating systems design and implementation (OSDI 22)},
  pages={521--538},
  year={2022}
}

@article{su2024roformer,
  title={Roformer: Enhanced transformer with rotary position embedding},
  author={Su, Jianlin and Ahmed, Murtadha and Lu, Yu and Pan, Shengfeng and Bo, Wen and Liu, Yunfeng},
  journal={Neurocomputing},
  volume={568},
  pages={127063},
  year={2024},
  publisher={Elsevier}
}

@inproceedings{xiao2024streamingllm,
  title={Efficient streaming language models with attention sinks},
  author={Xiao, Guangxuan and Tian, Yuandong and Chen, Beidi and Han, Song and Lewis, Mike},
  booktitle={International Conference on Learning Representations},
  volume={2024},
  pages={21875--21895},
  year={2024}
}

@article{zhang2023h2o,
  title={H2o: Heavy-hitter oracle for efficient generative inference of large language models},
  author={Zhang, Zhenyu and Sheng, Ying and Zhou, Tianyi and Chen, Tianlong and Zheng, Lianmin and Cai, Ruisi and Song, Zhao and Tian, Yuandong and R{\'e}, Christopher and Barrett, Clark and others},
  journal={Advances in neural information processing systems},
  volume={36},
  pages={34661--34710},
  year={2023}
}

@article{tang2024quest,
  title={Quest: Query-aware sparsity for efficient long-context llm inference},
  author={Tang, Jiaming and Zhao, Yilong and Zhu, Kan and Xiao, Guangxuan and Kasikci, Baris and Han, Song},
  journal={arXiv preprint arXiv:2406.10774},
  year={2024}
}

@article{gim2024promptcache,
  title={Prompt cache: Modular attention reuse for low-latency inference},
  author={Gim, In and Chen, Guojun and Lee, Seung-seob and Sarda, Nikhil and Khandelwal, Anurag and Zhong, Lin},
  journal={Proceedings of Machine Learning and Systems},
  volume={6},
  pages={325--338},
  year={2024}
}

@inproceedings{bai2024longbench,
  title={Longbench: A bilingual, multitask benchmark for long context understanding},
  author={Bai, Yushi and Lv, Xin and Zhang, Jiajie and Lyu, Hongchang and Tang, Jiankai and Huang, Zhidian and Du, Zhengxiao and Liu, Xiao and Zeng, Aohan and Hou, Lei and others},
  booktitle={Proceedings of the 62nd annual meeting of the association for computational linguistics (volume 1: Long papers)},
  pages={3119--3137},
  year={2024}
}

@misc{jiang2023mistral,
      title={Mistral 7B}, 
      author={Albert Q. Jiang and Alexandre Sablayrolles and Arthur Mensch and Chris Bamford and Devendra Singh Chaplot and Diego de las Casas and Florian Bressand and Gianna Lengyel and Guillaume Lample and Lucile Saulnier and others},
      year={2023},
      eprint={2310.06825},
      archivePrefix={arXiv},
      primaryClass={cs.CL},
      url={https://arxiv.org/abs/2310.06825}, 
}

@article{dubey2024llama3,
  title={The llama 3 herd of models},
  author={Grattafiori, Aaron and Dubey, Abhimanyu and Jauhri, Abhinav and Pandey, Abhinav and Kadian, Abhishek and Al-Dahle, Ahmad and Letman, Aiesha and Mathur, Akhil and Schelten, Alan and Vaughan, Alex and others},
  journal={arXiv preprint arXiv:2407.21783},
  year={2024}
}

@article{young2024yi,
  title={Yi: Open foundation models by 01. ai},
  author={Young, Alex and Chen, Bei and Li, Chao and Huang, Chengen and Zhang, Ge and Zhang, Guanwei and Wang, Guoyin and Li, Heng and Zhu, Jiangcheng and Chen, Jianqun and others},
  journal={arXiv preprint arXiv:2403.04652},
  year={2024}
}

@inproceedings{ho2020wikimqa,
  title={Constructing a multi-hop qa dataset for comprehensive evaluation of reasoning steps},
  author={Ho, Xanh and Nguyen, Anh-Khoa Duong and Sugawara, Saku and Aizawa, Akiko},
  booktitle={Proceedings of the 28th International Conference on Computational Linguistics},
  pages={6609--6625},
  year={2020}
}

@article{trivedi2022musique,
  title={MuSiQue: Multihop Questions via Single-hop Question Composition},
  author={Trivedi, Harsh and Balasubramanian, Niranjan and Khot, Tushar and Sabharwal, Ashish},
  journal={Transactions of the Association for Computational Linguistics},
  volume={10},
  pages={539--554},
  year={2022},
  publisher={MIT Press One Broadway, 12th Floor, Cambridge, Massachusetts 02142, USA~…}
}

@inproceedings{liu2024cachegen,
  title={Cachegen: Kv cache compression and streaming for fast large language model serving},
  author={Liu, Yuhan and Li, Hanchen and Cheng, Yihua and Ray, Siddhant and Huang, Yuyang and Zhang, Qizheng and Du, Kuntai and Yao, Jiayi and Lu, Shan and Ananthanarayanan, Ganesh and others},
  booktitle={Proceedings of the ACM SIGCOMM 2024 Conference},
  pages={38--56},
  year={2024}
}

@article{jin2024ragcache,
  title={Ragcache: Efficient knowledge caching for retrieval-augmented generation},
  author={Jin, Chao and Zhang, Zili and Jiang, Xuanlin and Liu, Fangyue and Liu, Shufan and Liu, Xuanzhe and Jin, Xin},
  journal={ACM Transactions on Computer Systems},
  volume={44},
  number={1},
  pages={1--27},
  year={2025},
  publisher={ACM New York, NY}
}

@inproceedings{qin2025mooncake,
  title={Mooncake: Trading more storage for less computation—a $\{$KVCache-centric$\}$ architecture for serving $\{$LLM$\}$ chatbot},
  author={Qin, Ruoyu and Li, Zheming and He, Weiran and Cui, Jialei and Ren, Feng and Zhang, Mingxing and Wu, Yongwei and Zheng, Weimin and Xu, Xinran},
  booktitle={23rd USENIX conference on file and storage technologies (FAST 25)},
  pages={155--170},
  year={2025}
}

@inproceedings{yu2025pensieve,
  title={Stateful large language model serving with pensieve},
  author={Yu, Lingfan and Lin, Jinkun and Li, Jinyang},
  booktitle={Proceedings of the Twentieth European Conference on Computer Systems},
  pages={144--158},
  year={2025}
}

@inproceedings{zhong2024distserve,
  title={$\{$DistServe$\}$: Disaggregating prefill and decoding for goodput-optimized large language model serving},
  author={Zhong, Yinmin and Liu, Shengyu and Chen, Junda and Hu, Jianbo and Zhu, Yibo and Liu, Xuanzhe and Jin, Xin and Zhang, Hao},
  booktitle={18th USENIX symposium on operating systems design and implementation (OSDI 24)},
  pages={193--210},
  year={2024}
}

@inproceedings{patel2024splitwise,
  title={Splitwise: Efficient generative llm inference using phase splitting},
  author={Patel, Pratyush and Choukse, Esha and Zhang, Chaojie and Shah, Aashaka and Goiri, {\'I}{\~n}igo and Maleki, Saeed and Bianchini, Ricardo},
  booktitle={2024 ACM/IEEE 51st Annual International Symposium on Computer Architecture (ISCA)},
  pages={118--132},
  year={2024},
  organization={IEEE}
}

@article{liu2024scissorhands,
  title={Scissorhands: Exploiting the persistence of importance hypothesis for llm kv cache compression at test time},
  author={Liu, Zichang and Desai, Aditya and Liao, Fangshuo and Wang, Weitao and Xie, Victor and Xu, Zhaozhuo and Kyrillidis, Anastasios and Shrivastava, Anshumali},
  journal={Advances in Neural Information Processing Systems},
  volume={36},
  pages={52342--52364},
  year={2023}
}

@article{chen2024arkvale,
  title={Arkvale: Efficient generative llm inference with recallable key-value eviction},
  author={Chen, Renze and Wang, Zhuofeng and Cao, Beiquan and Wu, Tong and Zheng, Size and Li, Xiuhong and Wei, Xuechao and Yan, Shengen and Li, Meng and Liang, Yun},
  journal={Advances in Neural Information Processing Systems},
  volume={37},
  pages={113134--113155},
  year={2024}
}

@article{liu2024lost,
  title={Lost in the middle: How language models use long contexts},
  author={Liu, Nelson F and Lin, Kevin and Hewitt, John and Paranjape, Ashwin and Bevilacqua, Michele and Petroni, Fabio and Liang, Percy},
  journal={Transactions of the association for computational linguistics},
  volume={12},
  pages={157--173},
  year={2024}
}

@inproceedings{jiang2023llmlingua,
  title={Llmlingua: Compressing prompts for accelerated inference of large language models},
  author={Jiang, Huiqiang and Wu, Qianhui and Lin, Chin-Yew and Yang, Yuqing and Qiu, Lili},
  booktitle={Proceedings of the 2023 conference on empirical methods in natural language processing},
  pages={13358--13376},
  year={2023}
}

@inproceedings{xu2024recomp,
  title={RECOMP: Improving retrieval-augmented LMs with context compression and selective augmentation},
  author={Xu, Fangyuan and Shi, Weijia and Choi, Eunsol},
  booktitle={International Conference on Learning Representations},
  volume={2024},
  pages={43478--43502},
  year={2024}
}

@article{lewis2020rag,
  title={Retrieval-augmented generation for knowledge-intensive nlp tasks},
  author={Lewis, Patrick and Perez, Ethan and Piktus, Aleksandra and Petroni, Fabio and Karpukhin, Vladimir and Goyal, Naman and K{\"u}ttler, Heinrich and Lewis, Mike and Yih, Wen-tau and Rockt{\"a}schel, Tim and others},
  journal={Advances in neural information processing systems},
  volume={33},
  pages={9459--9474},
  year={2020}
}

@article{nogueira2019passagererank,
  title={Passage Re-ranking with {BERT}},
  author={Nogueira, Rodrigo and Cho, Kyunghyun},
  journal={arXiv preprint arXiv:1901.04085},
  year={2019}
}

@inproceedings{reimers2019sentencebert,
  title={Sentence-bert: Sentence embeddings using siamese bert-networks},
  author={Reimers, Nils and Gurevych, Iryna},
  booktitle={Proceedings of the 2019 conference on empirical methods in natural language processing and the 9th international joint conference on natural language processing (EMNLP-IJCNLP)},
  pages={3982--3992},
  year={2019}
}

@inproceedings{karpukhin2020dpr,
  title={Dense Passage Retrieval for Open-Domain Question Answering},
  author={Karpukhin, Vladimir and O{\u{g}}uz, Barlas and Min, Sewon and Lewis,
    Patrick and Wu, Ledell and Edunov, Sergey and Chen, Danqi and Yih, Wen-tau},
  booktitle={Proceedings of the 2020 Conference on Empirical Methods in Natural
    Language Processing (EMNLP)},
  year={2020}
}

@inproceedings{yang2018hotpotqa,
  title={{HotpotQA}: A Dataset for Diverse, Explainable Multi-hop Question
    Answering},
  author={Yang, Zhilin and Qi, Peng and Zhang, Saizheng and Bengio, Yoshua and
    Cohen, William W. and Salakhutdinov, Ruslan and Manning, Christopher D.},
  booktitle={Proceedings of the 2018 Conference on Empirical Methods in Natural
    Language Processing (EMNLP)},
  year={2018}
}

@article{merth2024superposition,
  title={Superposition prompting: Improving and accelerating retrieval-augmented generation},
  author={Merth, Thomas and Fu, Qichen and Rastegari, Mohammad and Najibi, Mahyar},
  journal={arXiv preprint arXiv:2404.06910},
  year={2024}
}

@inproceedings{jiang2024longllmlingua,
  title={Longllmlingua: Accelerating and enhancing llms in long context scenarios via prompt compression},
  author={Jiang, Huiqiang and Wu, Qianhui and Luo, Xufang and Li, Dongsheng and Lin, Chin-Yew and Yang, Yuqing and Qiu, Lili},
  booktitle={Proceedings of the 62nd Annual Meeting of the Association for Computational Linguistics (Volume 1: Long Papers)},
  pages={1658--1677},
  year={2024}
}

@article{yang2025ape,
  title={{APE}: Faster and Longer Context-Augmented Generation via Adaptive
    Parallel Encoding},
  author={Yang, Xinyu and Chen, Tianqi and Chen, Beidi},
  journal={arXiv preprint arXiv:2502.05431},
  year={2025}
}

@article{sun2024blockattention,
      title={Block-Attention for Efficient Prefilling}, 
      author={Dongyang Ma and Yan Wang and Lan Tian},
      year={2025},
      eprint={2409.15355},
      archivePrefix={arXiv},
      primaryClass={cs.LG},
      url={https://arxiv.org/abs/2409.15355}, 
}

@article{schick2023toolformer,
  title={Toolformer: Language models can teach themselves to use tools},
  author={Schick, Timo and Dwivedi-Yu, Jane and Dess{\`\i}, Roberto and Raileanu, Roberta and Lomeli, Maria and Hambro, Eric and Zettlemoyer, Luke and Cancedda, Nicola and Scialom, Thomas},
  journal={Advances in neural information processing systems},
  volume={36},
  pages={68539--68551},
  year={2023}
}

@article{yao2022react,
  title={React: Synergizing reasoning and acting in language models},
  author={Yao, Shunyu and Zhao, Jeffrey and Yu, Dian and Du, Nan and Shafran, Izhak and Narasimhan, Karthik and Cao, Yuan},
  journal={arXiv preprint arXiv:2210.03629},
  year={2022}
}

@article{wang2026prophetkv,
  title={ProphetKV: User-Query-Driven Selective Recomputation for Efficient KV Cache Reuse in Retrieval-Augmented Generation},
  author={Wang, Shihao and Chen, Jiahao and Pan, Yanqi and Huang, Hao and Hao, Yichen and Zou, Xiangyu and Xia, Wen and Zhang, Wentao and Qiu, Chongyang and Wang, Pengfei},
  journal={arXiv preprint arXiv:2602.02579},
  year={2026}
}

@misc{kamradt2024needle,
  author       = {Gregory Kamradt},
  title        = {Needle In A Haystack -- Pressure Testing {LLMs}},
  year         = {2023},
  howpublished = {\url{https://github.com/gkamradt/LLMTest_NeedleInAHaystack}},
  note         = {Accessed 2026}
}

@inproceedings{gliwa2019samsum,
  title={SAMSum corpus: A human-annotated dialogue dataset for abstractive summarization},
  author={Gliwa, Bogdan and Mochol, Iwona and Biesek, Maciej and Wawer, Aleksander},
  booktitle={Proceedings of the 2nd Workshop on New Frontiers in Summarization},
  pages={70--79},
  year={2019}
}

@inproceedings{fabbri2019multi,
  title={Multi-news: A large-scale multi-document summarization dataset and abstractive hierarchical model},
  author={Fabbri, Alexander Richard and Li, Irene and She, Tianwei and Li, Suyi and Radev, Dragomir},
  booktitle={Proceedings of the 57th annual meeting of the association for computational linguistics},
  pages={1074--1084},
  year={2019}
}

@article{yan2026qcfuse,
      title={QCFuse: Query-Aware Cache Fusion via Compressed View for Efficient RAG Serving}, 
      author={Jianxin Yan and Wangze Ni and Zhenxin Li and Jiabao Jin and Zhitao Shen and Haoyang Li and Jia Zhu and Peng Cheng and Xuemin Lin and Lei Chen and Kui Ren},
      year={2026},
      eprint={2606.05875},
      archivePrefix={arXiv},
      primaryClass={cs.AI},
      url={https://arxiv.org/abs/2606.05875}, 
}

@article{yang2025cacheclip,
  title={Cacheclip: Accelerating rag with effective kv cache reuse},
  author={Yang, Bin and Leng, Qiuyu and Zeng, Jun and Wu, Zhenhua},
  journal={arXiv preprint arXiv:2510.10129},
  year={2025}
}
